\documentclass[sigconf,nonacm]{acmart}

\usepackage{listings}
\usepackage{booktabs}
\usepackage{array}
\newcolumntype{L}[1]{>{\raggedright\arraybackslash}p{#1}}
\usepackage{balance}
\usepackage{pifont}
\usepackage{tikz}
\usetikzlibrary{positioning, arrows.meta, fit, backgrounds, calc}
\usepackage{algorithm}
\usepackage{algpseudocode}

\graphicspath{{figures/}}

\newcommand{\cmark}{\ding{51}}
\newcommand{\xmark}{\ding{55}}
\newcommand{\pmark}{$\sim$}
\newcommand{\namark}{--}

\definecolor{cbBlue}{HTML}{0072B2}
\definecolor{cbGreen}{HTML}{009E73}
\definecolor{cbOrange}{HTML}{E69F00}
\definecolor{cbVerm}{HTML}{D55E00}
\definecolor{codebg}{HTML}{F5F5F5}
\definecolor{codegreen}{HTML}{2E7D32}
\definecolor{codegray}{HTML}{616161}
\definecolor{codeblue}{HTML}{1565C0}

\lstdefinestyle{pythonstyle}{
  backgroundcolor=\color{codebg},
  basicstyle=\ttfamily\scriptsize,
  keywordstyle=\color{codeblue}\bfseries,
  stringstyle=\color{codegreen},
  commentstyle=\color{codegray}\itshape,
  breaklines=true,
  frame=single,
  framerule=0.4pt,
  language=Python,
  showstringspaces=false,
  xleftmargin=0.6em,
  xrightmargin=0.4em,
  aboveskip=0.4em,
  belowskip=0.4em,
}
\lstdefinestyle{bashstyle}{
  backgroundcolor=\color{codebg},
  basicstyle=\ttfamily\scriptsize,
  breaklines=true,
  frame=single,
  framerule=0.4pt,
  showstringspaces=false,
  columns=fullflexible,
  keepspaces=true,
  xleftmargin=0.6em,
  xrightmargin=0.4em,
  aboveskip=0.4em,
  belowskip=0.4em,
}

\expandafter\def\expandafter\UrlBreaks\expandafter{\UrlBreaks\do\-}

\newcommand{\repourl}{https://github.com/uri-airi-lab/EcoCode}

\begin{document}

\title{EcoCodes: Phase-Aware, Per-Process Energy and Carbon Measurement for Machine Learning Workloads}

\author{Mohamed Aziz Khezami}
\affiliation{%
  \institution{University of Rhode Island}
  \city{Kingston, RI}
  \country{USA}}
\email{mohamedazizkhezami@gmail.com}

\author{Chan Young Koh}
\affiliation{%
  \institution{University of Rhode Island}
  \city{Kingston, RI}
  \country{USA}}
\email{ckoh@bryant.edu}

\author{Abdeltawab Hendawi}
\affiliation{%
  \institution{University of Rhode Island}
  \city{Kingston, RI}
  \country{USA}}
\email{hendawi@uri.edu}

\begin{abstract}
Training and serving machine learning models consumes a great deal of energy, yet developers rarely know how much of it their own job uses or where it goes. Most measurement tools report a single number for the whole machine, which mixes the workload with everything else running on the host and says nothing about which phase of training or inference was responsible. We present EcoCodes, an open-source tool that measures the energy of one program and its child processes and ties each measurement to the phase the program is in. EcoCodes reads the hardware energy counters available on Linux, macOS, Windows, and NVIDIA GPUs, and gives the monitored processes their share of CPU, memory, and GPU energy. A lightweight Python SDK, with ready-made callbacks for seven frameworks including HuggingFace Transformers, PyTorch Lightning, and vLLM, labels the measurements with phases such as the forward pass, the optimizer step, prefill, or decode. Results can be written to local files, scraped by Prometheus, or followed live on a web dashboard that also reports carbon emissions and cost.
The source code and documentation are available at: \\ 
\url{https://github.com/uri-airi-lab/EcoCode} \\
\url{https://ecocodes.harmonyhpc.io/} 
\end{abstract}



\maketitle

\section{Introduction}
\label{sec:intro}

Training and serving machine learning models has a well-documented energy cost. Training BLOOM-176B emitted an estimated 24.7\,t CO\textsubscript{2}eq from electricity alone, and 50.5\,t once idle power and the manufacturing of the hardware are included~\cite{luccioni2023bloom}. Generative inference, in turn, uses far more energy than task-specific models~\cite{luccioni2024power}. Model developers now publish such figures themselves: Meta reports 2,040\,t CO\textsubscript{2}eq (location-based) for training Llama~3.1 70B~\cite{grattafiori2024llama3, meta2024llama31card}, and Mistral AI reports 20.4\,kt CO\textsubscript{2}eq for training Mistral Large~2 and serving it for 18 months~\cite{mistral2025lca}. Energy is increasingly treated as a cost to report alongside accuracy and latency~\cite{schwartz2020green}.

These figures, however, are totals published after the fact. A developer working on a model today still struggles to answer three practical questions:

\begin{itemize}
    \item \textbf{RQ1.} How much energy does my job use, separately from everything else running on the machine?
    \item \textbf{RQ2.} Which phase of the job spends that energy?
    \item \textbf{RQ3.} What does it amount to in carbon emissions and money?
\end{itemize}

Existing tools answer these questions only in part. Some attribute CPU energy to individual processes, others measure GPUs or named code regions, but none of the tools we compared (Section~\ref{sec:comparison}) attributes GPU energy to individual processes or records the phases that ML frameworks report. None of them can tell, on its own, whether a joule was spent in a forward pass, a gradient update, or evaluation.

We present EcoCodes, an open-source tool designed around these three questions. A monitor written in Rust reads the hardware energy counters and gives the monitored program its share of each component's energy, while a Python SDK labels every measurement with the phase and metrics the program reports. EcoCodes runs on Linux, macOS, and Windows.

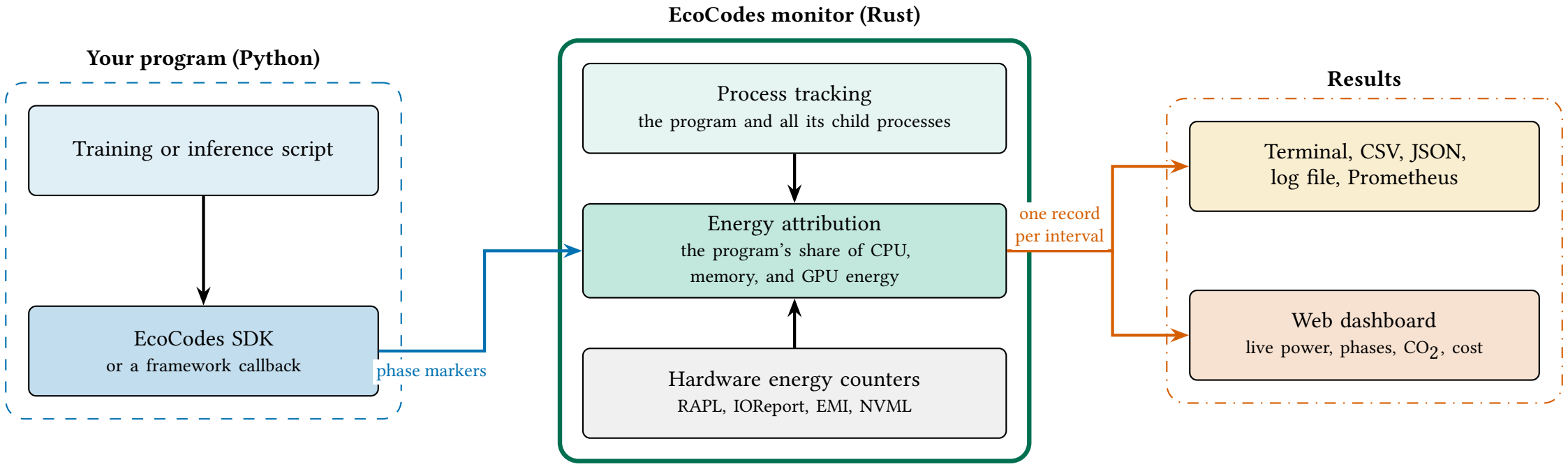
\begin{figure*}[t]
\centering
\begin{tikzpicture}[
    font=\scriptsize,
    box/.style={draw, rounded corners=2pt, align=center, inner sep=3pt, minimum height=0.85cm},
    grp/.style={rounded corners=5pt, inner sep=6pt},
    arr/.style={-{Stealth[length=5pt]}, thick},
    lab/.style={font=\tiny, align=center, fill=white, inner sep=1pt},
]
\node[box, fill=cbBlue!12, text width=3.1cm] (script) at (0,0.95) {Training or inference script};
\node[box, fill=cbBlue!24, text width=3.1cm] (sdk) at (0,-0.95) {EcoCodes SDK\\{\tiny or a framework callback}};

\node[box, fill=cbGreen!10, text width=3.8cm] (track) at (5.6,1.35) {Process tracking\\{\tiny the program and all its child processes}};
\node[box, fill=cbGreen!24, text width=3.8cm] (attr) at (5.6,0) {Energy attribution\\{\tiny the program's share of CPU, memory, and GPU energy}};
\node[box, fill=gray!12, text width=3.8cm] (hw) at (5.6,-1.35) {Hardware energy counters\\{\tiny RAPL, IOReport, EMI, NVML}};

\node[box, fill=cbOrange!18, text width=3.1cm] (local) at (11.0,0.8) {Terminal, CSV, JSON,\\log file, Prometheus};
\node[box, fill=cbVerm!18, text width=3.1cm] (dash) at (11.0,-0.8) {Web dashboard\\{\tiny live power, phases, CO\textsubscript{2}, cost}};

\begin{scope}[on background layer]
  \node[grp, draw=cbBlue, dashed, fit=(script)(sdk), label={[font=\scriptsize\bfseries]above:Your program (Python)}] {};
  \node[grp, draw=cbGreen!70!black, very thick, fit=(track)(attr)(hw), label={[font=\scriptsize\bfseries]above:EcoCodes monitor (Rust)}] {};
  \node[grp, draw=cbVerm, dash dot, fit=(local)(dash), label={[font=\scriptsize\bfseries]above:Results}] {};
\end{scope}

\draw[arr] (script) -- (sdk);
\draw[arr, cbBlue] (sdk.east) -- node[lab, below=2pt] {phase markers} ($(sdk.east)+(1.0,0)$) |- (attr.west);
\draw[arr] (track) -- (attr);
\draw[arr] (hw) -- (attr);
\draw[arr, cbVerm] (attr.east) -- node[lab, above] {one record\\per interval} ($(attr.east)+(1.0,0)$) |- (local.west);
\draw[arr, cbVerm] ($(attr.east)+(1.0,0)$) |- (dash.west);
\end{tikzpicture}
\caption{How EcoCodes works. The program sends short phase markers; the monitor tracks its processes, reads the hardware counters, and produces one record per sampling interval.}
\label{fig:architecture}
\end{figure*}

\section{What Is EcoCodes?}
\label{sec:what}

EcoCodes can be used in two ways. The simplest is the command-line tool, which wraps any program without code changes and measures it together with every process it starts, such as data-loader workers or distributed training ranks:

\par\noindent\begin{minipage}{\linewidth}
\begin{lstlisting}[style=bashstyle]
ecocodes doctor
ecocodes run -o csv -f energy.csv -- python train.py
ecocodes run -o online --project demo -- torchrun --nproc-per-node=4 train.py
\end{lstlisting}
\end{minipage}\par

\noindent The first command reports which energy sensors the machine offers and, when one is missing, how to enable it.

To measure only part of a script, or to tell EcoCodes what the script is doing, developers use the Python SDK. A run is opened with a context manager or a decorator, and the script can report its current phase, its loss, or any other metric along the way. For seven frameworks, a single callback does this automatically (Example~\ref{lst:hf}, Table~\ref{tab:integrations}).

\par\noindent\begin{minipage}{\linewidth}
\begin{lstlisting}[style=pythonstyle, caption={Measuring a HuggingFace training run. The callback reports the training phase, step, loss, and learning rate.}, label={lst:hf}]
import ecocodes
from ecocodes.integrations.huggingface import EcoCodesCallback

with ecocodes.run("sft-qwen2.5", exporter="csv",
                 output_file="energy.csv") as eco:
    trainer = Trainer(model=model, args=training_args,
                      train_dataset=dataset,
                      callbacks=[EcoCodesCallback(eco)])
    trainer.train()
\end{lstlisting}
\end{minipage}\par

Either way, EcoCodes produces one record per sampling interval. Each record holds the CPU, memory, and GPU energy attributed to the monitored processes, how much of each resource they used, and the latest phase and metrics. Records can be printed in the terminal, written to CSV, JSON, or a log file, exposed to Prometheus, or uploaded to the web dashboard\footnote{\url{https://ecocodes.harmonyhpc.io/}}.

\section{How EcoCodes Works}
\label{sec:how}

\subsection{Architecture}
\label{sec:overview}

Figure~\ref{fig:architecture} shows how the pieces fit together. All measurement happens in a separate monitor process written in Rust. The user's program never reads a sensor; through the SDK it only sends short messages, called markers, that describe what it is doing, for example that a forward pass has started. The training process therefore runs no monitoring threads and can safely fork data-loader workers and distributed ranks. The SDK uses only the Python standard library, so installing it does not pull additional packages into machine learning environments.

The SDK connects to the monitor on its own. When the script is launched with \texttt{ecocodes run}, the command-line tool is already measuring and the SDK simply forwards markers to it. When the script opens a run itself, the SDK starts the monitor in the background, points it at the script's process, and stops it when the run ends. On each platform the monitor reads whichever energy counters the hardware and operating system provide (Table~\ref{tab:platforms}).

\begin{table}[t]
\caption{Energy sources per platform. M: hardware counter; E: estimate (integrated power or an operating-system estimate).}
\label{tab:platforms}
\centering
\scriptsize
\setlength{\tabcolsep}{2.5pt}
\begin{tabular}{@{}L{1.0cm}L{1.95cm}L{1.85cm}L{1.15cm}L{1.6cm}@{}}
\toprule
& Linux & macOS (Apple Silicon) & macOS (Intel) & Windows \\
\midrule
CPU & RAPL (M); board sensors on ARM servers (M/E) & IOReport (M); per-process energy from macOS (E) & SMC power (E) & Energy Meter Interface, where present (M) \\
Memory & RAPL (M) & IOReport (M) & \namark & Energy Meter Interface (M) \\
GPU & NVML (M) & IOReport (M) & \namark & NVML (M) \\
Admin rights & once, to grant read access & no & no & no \\
\bottomrule
\end{tabular}
\end{table}

\subsection{Sampling and Energy Attribution}

Once per sampling interval (one second by default, adjustable down to 0.1\,s), the monitor runs the cycle in Algorithm~\ref{alg:loop}. It first looks up the monitored program and all of its descendants, so that workers started during the run are counted as soon as they appear. It then reads how much energy each component consumed during the interval and gives the monitored processes their share of it.

\begin{algorithm}[t]
\caption{One EcoCodes sampling cycle (simplified).}
\label{alg:loop}
\small
\begin{algorithmic}[1]
\State $T \gets$ root PID and all its descendants \Comment{rebuilt every tick}
\State $c \gets \mathit{CPUtime}(T) / (\Delta t \cdot \mathit{cores})$
\State $m \gets \mathit{memory}(T) / \mathit{physical\ memory}$
\ForAll{sensor channels $k$}
    \State $E_k \gets$ energy since last read \Comment{wrap/reset corrected}
    \If{$k$ is a GPU} $\hat{E}_k \gets E_k \cdot s_k$ \Comment{Eq.~\ref{eq:gpu}, or sensor share}
    \ElsIf{$k$ is DRAM} $\hat{E}_k \gets E_k \cdot m$
    \ElsIf{OS reports CPU energy of $T$} $\hat{E}_k \gets \min(E_T, E_k)$
    \Else{} $\hat{E}_k \gets E_k \cdot c$ \Comment{CPU, iGPU, other}
    \EndIf
\EndFor
\State emit record $\{\hat{E}_k\}$, usage, latest markers to the exporter
\end{algorithmic}
\end{algorithm}

Energy counters measure a whole CPU, memory system, or GPU, not a single process. EcoCodes splits CPU energy by the share of total CPU capacity the monitored processes used, and memory energy by their share of physical memory. The rest, including the part of idle power that falls to unused capacity, is not charged to them, and the attributed energy never exceeds what the hardware measured. On Apple Silicon, where macOS reports CPU energy per process, EcoCodes uses that value directly. The split is an estimate: it assumes that, within one interval, a component's energy grows in proportion to how much of it a process uses.

For NVIDIA GPUs, the driver reports how busy each process kept four units of the GPU: the streaming multiprocessors (SM) that run compute kernels, the memory controller, and the video encoder and decoder. EcoCodes weights each unit by how busy it was overall, so the GPU's dominant activity counts most. The monitored processes receive the share $s$ of the energy $E_{\mathrm{GPU}}$ the GPU used during the interval:
\begin{equation}
\hat{E}_{\mathrm{GPU}} = E_{\mathrm{GPU}} \cdot s, \quad
s = \frac{\sum_{j} w_j\, U^T_j}{\sum_{j} w_j\, U_j}, \quad
w_j = \frac{U_j}{\sum_{k} U_k}
\label{eq:gpu}
\end{equation}
Here $j$ ranges over the four units $\{\mathrm{SM}, \mathrm{mem}, \mathrm{enc}, \mathrm{dec}\}$. $U_j$ is the utilization of unit $j$ by all processes, summed over the interval's samples, and $U^T_j$ is the same sum restricted to the monitored processes $T$. The weight $w_j$ is unit $j$'s fraction of all GPU activity in the interval, so the four weights add up to one. For example, a training job keeps the SM busiest, so the SM dominates the weights, while a video transcode puts the weight on the encoder and decoder. The shares of all processes on a GPU add up to one. macOS does not report GPU energy per process, so on a Mac EcoCodes credits the run with the GPU's full energy whenever the run has used the GPU in the last five seconds.

The monitor itself is light. On an Apple M1 Pro it used 12\,MB of memory and 2.4\% of one CPU core at the default interval, and 19.8\% of one core when sampling every 0.1\,s. On a Linux laptop with an NVIDIA GPU, where NVML is queried as well, it used 28\,MB, 2.7\% of one core at the default interval, and 24.6\% at 0.1\,s.

\subsection{Carbon and Cost}
\label{sec:carbon}

EcoCodes converts a run's energy into emissions by multiplying it by the carbon intensity of the electricity grid and by the power usage effectiveness (PUE) of the data center. For local results, the user can pass the grid intensity and an electricity price on the command line; otherwise EcoCodes uses the world average of 445\,gCO\textsubscript{2}eq/kWh~\cite{iea2025electricity}. On the dashboard, each project uses the annual intensity of its country or US state from Ember~\cite{ember2026}, or a value the user enters, together with its own PUE and price.

\subsection{Phase Markers and Framework Integrations}
\label{sec:integrations}

Each record carries the latest phase and metrics the program reported, so every measurement says both how much energy was used and what the program was doing at the time. Table~\ref{tab:integrations} lists what each integration marks. The phases follow what each framework makes visible: HuggingFace, TRL, and Keras offer no hook between the forward and backward pass, so they mark the two together, while Lightning and DeepSpeed mark them separately. TRL has separate callbacks for SFT, DPO, and GRPO because these methods spend energy differently, for example through the reference-model forward pass that DPO adds to every step. In distributed training only the first rank sends markers, and multi-GPU jobs should be launched through \texttt{ecocodes run} so that the monitor sees every rank. Phases shorter than the sampling interval are merged into the sample around them.

\begin{table}[t]
\caption{Phases marked by each framework integration. All integrations also report the training step and, where available, loss and learning rate.}
\label{tab:integrations}
\centering
\scriptsize
\setlength{\tabcolsep}{3pt}
\begin{tabular}{@{}L{2.0cm}L{6.0cm}@{}}
\toprule
Framework & Phases \\
\midrule
HuggingFace Transformers & \texttt{forward\_backward}, \texttt{optimizer\_step}, \texttt{eval}, \texttt{checkpoint\_save} \\
HuggingFace TRL (SFT, DPO) & \texttt{forward\_backward}, then \texttt{optimizer\_step} or \texttt{dpo\_update} \\
HuggingFace TRL (GRPO) &\texttt{policy\_rollout}, \texttt{grpo\_update} \\
PyTorch Lightning & \texttt{forward}, \texttt{backward}, \texttt{optimizer\_step}, \texttt{eval} \\
Keras & \texttt{forward\_backward}, \texttt{optimizer\_step}, \texttt{eval} \\
DeepSpeed & \texttt{forward}, \texttt{backward}, \texttt{optimizer\_step} \\
vLLM & \texttt{prefill} until the first token, then \texttt{decode} \\
ONNX Runtime & \texttt{model\_load}, \texttt{prefill}, \texttt{decode} \\
\bottomrule
\end{tabular}
\end{table}

\section{Use Cases}
\label{sec:demo}

The following scenarios show how EcoCodes answers the questions listed in the introduction.

\subsection{One Tool on Three Platforms}
A user starts by running \texttt{ecocodes doctor} to see what the machine can measure. On a Mac it reports CPU, GPU, Neural Engine, and memory energy without administrator rights; on Linux it lists the CPU counters and NVIDIA GPUs; on Windows it shows whether the firmware exposes an energy meter. The same \texttt{ecocodes run} command then works unchanged on all three systems.

\subsection{Isolating One Workload (RQ1)}
To measure one job on a shared machine, a user wraps it with \texttt{ecocodes run}, without changing its code. Here the job is the MNIST example from the repository, running next to an unrelated background load:
\par\noindent\begin{minipage}{\linewidth}
\begin{lstlisting}[style=bashstyle]
ecocodes run -o csv -f mnist.csv -- python script.py
\end{lstlisting}
\end{minipage}\par
\noindent Every second, the terminal shows the power attributed to the MNIST job, while nvidia-smi shows the power of the whole GPU. Because each process is charged only for its own share, the attributed figures follow MNIST's activity rather than everything the machine is doing. This makes it practical to measure third-party training scripts, scheduled jobs, or tools the user does not own.

\subsection{Following a Training Run Live (RQ2, RQ3)}
The repository's ResNet-18 example on CIFAR-10 reports every kind of marker and streams its run to the dashboard. The API key is obtained by registering on the web app:
\par\noindent\begin{minipage}{\linewidth}
\begin{lstlisting}[style=bashstyle]
ECOCODES_API_KEY=ecocodes_... python demo_training.py
\end{lstlisting}
\end{minipage}\par
\begin{figure}[t]
\centering
\setlength{\fboxsep}{0pt}\setlength{\fboxrule}{0.4pt}%
\fbox{\includegraphics[width=\dimexpr\columnwidth-0.8pt\relax, trim={4 0 48 0}, clip]{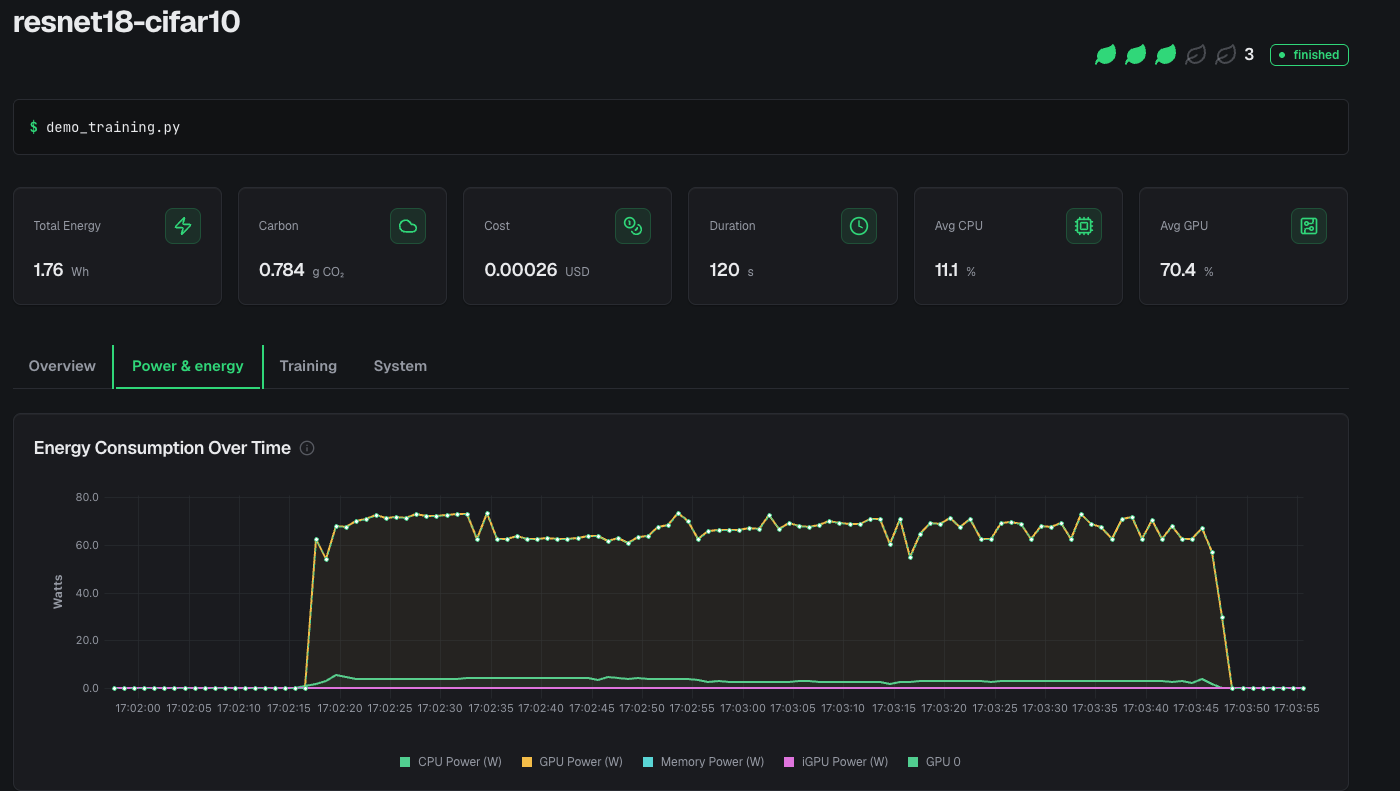}}
\caption{A ResNet-18 training run on CIFAR-10, measured on a Linux laptop with an NVIDIA GPU, on the EcoCodes dashboard: energy, carbon, cost, utilization, leaf score, and power per component.}
\label{fig:dashboard}
\end{figure}

\noindent On the dashboard (Figure~\ref{fig:dashboard}), the user watches the power of each component update every second next to a timeline of training phases, and sees how much energy goes to loading data, forward and backward passes, optimizer steps, and evaluation. Energy-intensive parts of the run appear as labeled peaks that point the user at what to optimize (RQ2). Training metrics reported through the same markers, such as loss, learning rate, and accuracy, appear alongside, so energy can be read next to training progress. When the run ends, the dashboard reports its emissions and cost, translates them into everyday equivalents such as kilometers driven, and rates the run from 0.5 to 5 leaves based on hardware utilization, grid intensity, and PUE (RQ3).

\subsection{Profiling Inference Phases (RQ2)}
A user runs a large language model (LLM) with vLLM, a widely used library for LLM inference. Answering a prompt has two phases: \emph{prefill}, when the model reads the whole prompt, and \emph{decode}, when it generates the answer one token at a time. EcoCodes labels each sample with the phase it belongs to. Prefill is limited by compute and decode by memory bandwidth~\cite{patel2024splitwise}, so seeing the two apart tells a developer whether shorter prompts, cache reuse, or larger batches would save more energy. On a laptop without an NVIDIA GPU, the ONNX Runtime integration gives the same split for a small local model.

\section{Comparison with Existing Tools}
\label{sec:comparison}

\begin{table}[t]
\caption{Energy tools for ML workloads, checked against their documentation and source in November 2026 (CodeCarbon 3.3.2, Carbontracker 2.4.2, Scaphandre 1.0.3, PowerJoular 2.0.0-rc1, EnergiBridge 0.0.7, Zeus 0.17.0). \cmark{} yes, \pmark{} partial, \xmark{} no, \namark{} not applicable.}
\label{tab:comparison}
\centering
\scriptsize
\setlength{\tabcolsep}{2.4pt}
\begin{tabular}{@{}l c c c c c c c@{}}
\toprule
& \rotatebox{70}{EcoCodes} & \rotatebox{70}{CodeCarbon} & \rotatebox{70}{Carbontracker} & \rotatebox{70}{Scaphandre} & \rotatebox{70}{PowerJoular} & \rotatebox{70}{EnergiBridge} & \rotatebox{70}{Zeus} \\
\midrule
Hardware energy counters      & \cmark & \pmark$^a$ & \cmark & \cmark & \cmark & \cmark & \cmark \\
DRAM energy                   & \cmark & \pmark$^b$ & \cmark & \cmark & \xmark & \pmark$^c$ & \cmark \\
\addlinespace[2pt]
Per-process CPU energy        & \cmark & \pmark$^d$ & \xmark & \cmark & \cmark & \xmark & \xmark \\
Per-process GPU energy        & \cmark$^e$ & \xmark & \xmark & \xmark & \xmark & \xmark & \xmark \\
Includes child processes      & \cmark & \pmark$^d$ & \namark & \xmark & \pmark$^f$ & \namark & \namark \\
\addlinespace[2pt]
Phase or region labels        & \cmark & \pmark$^g$ & \pmark$^h$ & \xmark & \xmark & \xmark & \pmark$^g$ \\
ML framework integrations (count) & 7$^t$ & 1$^i$ & 0 & 0 & 0 & 0 & 1$^u$ \\
Inference phases (prefill/decode) & \cmark & \xmark & \xmark & \xmark & \xmark & \xmark & \xmark \\
\addlinespace[2pt]
Carbon estimate               & \cmark & \cmark & \cmark & \xmark & \xmark & \xmark & \cmark \\
Cost estimate                 & \cmark & \xmark & \xmark & \xmark & \xmark & \xmark & \cmark \\
Live web dashboard            & \cmark & \pmark$^j$ & \xmark & \pmark$^k$ & \xmark & \xmark & \pmark$^k$ \\
\addlinespace[2pt]
Linux                         & \cmark & \cmark & \cmark & \cmark & \cmark & \cmark & \cmark \\
macOS                         & \cmark & \pmark$^l$ & \cmark & \xmark & \cmark & \cmark & \cmark \\
Windows                       & \pmark$^m$ & \cmark & \xmark & \pmark$^n$ & \cmark & \cmark & \pmark$^m$ \\
No root or admin needed       & \pmark$^o$ & \cmark$^p$ & \xmark & \xmark & \pmark$^r$ & \pmark$^s$ & \pmark$^q$ \\
\bottomrule
\end{tabular}

\smallskip
\begin{minipage}{\columnwidth}
\raggedright\tiny
$^a$RAPL and EMI; load or TDP model on Apple Silicon and when counters are unreadable.
$^b$RAPL DRAM is opt-in; RAM power is otherwise modeled from DIMM count.
$^c$Intel MSR path only.
$^d$Process mode: CPU-time share of the process and its children; GPU stays machine-wide.
$^e$NVIDIA by NVML samples (Eq.~\ref{eq:gpu}); Apple GPU whole-device while in use.
$^f$All processes of a named application (\texttt{-a}).
$^g$Manually opened tasks or windows.
$^h$Per epoch.
$^i$Automatic HuggingFace \texttt{Trainer} callback.
$^j$Online dashboard with periodic uploads; local viewer after the run.
$^k$Through Prometheus and an external Grafana.
$^l$Apple Silicon uses a CPU-load model; energy counters need \texttt{sudo}.
$^m$CPU energy only on PCs with an Energy Meter Interface.
$^n$Through a kernel driver; Windows packages discontinued in 1.0.3.
$^o$One-time permission setup on Linux; none on macOS and Windows.
$^p$Falls back to estimates when counters are unreadable.
$^q$GPU and Apple Silicon without root; RAPL through a privileged daemon.
$^r$\texttt{sudo} on Linux and macOS; none with Windows EMI.
$^s$Root or a capability on Linux, an elevated prompt on Windows.
$^t$Listed in Table~\ref{tab:integrations}.
$^u$HuggingFace \texttt{Trainer} callback that tunes the GPU power limit.
\end{minipage}
\end{table}

Table~\ref{tab:comparison} compares EcoCodes with six open-source tools. CodeCarbon~\cite{codecarbon}, the most widely used in the ML community, can split CPU and memory energy by process but always reports the GPU as a whole. Carbontracker~\cite{anthony2020carbontracker} measures training epoch by epoch and predicts the footprint of a full run from its first epochs. Scaphandre~\cite{scaphandre} and PowerJoular~\cite{noureddine2022powerjoular} attribute CPU power to processes but measure GPUs, if at all, for the whole device. EnergiBridge~\cite{sallou2023energibridge} measures whole systems on all three operating systems, and Zeus~\cite{you2023zeus, zeussoftware} measures the energy of named code regions on GPUs and CPUs. Like most of these tools, EcoCodes builds on RAPL and NVML, which closely track external power meters~\cite{jay2023power}.

System utilities such as \texttt{htop} and \texttt{nvtop} made it normal to ask which process is using the CPU or GPU right now. EcoCodes brings that same per-process view to energy and adds the machine learning timeline on top. To our knowledge, it is the only tool among those compared that attributes GPU energy to individual processes and labels its measurements with the phases ML frameworks report.

\section{Limitations and Future Work}
\label{sec:conclusion}
EcoCodes measures total energy with hardware counters, but the split between processes is an estimate. Memory energy is divided by how much memory each process holds rather than how much data it moves, which undercounts small processes that stream data. On Linux the CPU figure is the whole processor package, so it includes the caches and memory controller, and on processors without a separate graphics counter also the integrated GPU; Intel Macs report power rather than energy, so their values are less precise. On Apple Silicon a run is charged for the whole GPU while it uses it, which overstates its share when another application uses the GPU heavily at the same time. Most Windows desktops expose no CPU energy counter, so there EcoCodes measures only NVIDIA GPUs. Recent Linux kernels also restrict the CPU counters to administrators, because fine-grained energy readings can leak information~\cite{lipp2021platypus}, so a one-time permission change is needed. Finally, we have not yet compared the per-process split against an external power meter.

Future work includes support for AMD GPUs, a memory split based on actual traffic, validation against external meters, and using EcoCodes's measurements inside hyperparameter search and continuous integration.

\section{Availability}
\label{sec:availability}
EcoCodes is open source under the AGPL-3.0 license at \url{\repourl}, and the hosted dashboard is available at \url{https://ecocodes.harmonyhpc.io/}. This paper describes version 2.0.1. It installs from PyPI with Python 3.9 or later:

\par\noindent\begin{minipage}{\linewidth}
\begin{lstlisting}[style=bashstyle]
pip install ecocodes
\end{lstlisting}
\end{minipage}\par

\begin{acks}
This work was supported by URI RISE-UP and the Office of Naval Research, award number N00014-23-1-2022. We thank the University of Rhode Island, where this work was carried out, for providing the computing resources, the environment, and the support that made EcoCodes possible. We are also grateful to the members of the AI for Research and Innovation Lab (AIRI-Lab) at the University of Rhode Island, who tested early versions of the tool and whose feedback shaped its design.
\end{acks}

\balance
\bibliographystyle{ACM-Reference-Format}
\bibliography{references}

@article{luccioni2023bloom,
  author    = {Luccioni, Alexandra Sasha and Viguier, Sylvain and Ligozat, Anne-Laure},
  title     = {Estimating the Carbon Footprint of {BLOOM}, a 176{B} Parameter Language Model},
  journal   = {Journal of Machine Learning Research},
  volume    = {24},
  number    = {253},
  pages     = {1--15},
  year      = {2023},
  url       = {https://jmlr.org/papers/v24/23-0069.html}
}

@inproceedings{luccioni2024power,
  author    = {Luccioni, Sasha and Jernite, Yacine and Strubell, Emma},
  title     = {Power Hungry Processing: Watts Driving the Cost of {AI} Deployment?},
  booktitle = {Proceedings of the 2024 ACM Conference on Fairness, Accountability, and Transparency (FAccT '24)},
  pages     = {85--99},
  publisher = {ACM},
  year      = {2024},
  doi       = {10.1145/3630106.3658542},
  address   = {Rio de Janeiro, Brazil}
}

@article{schwartz2020green,
  author    = {Schwartz, Roy and Dodge, Jesse and Smith, Noah A. and Etzioni, Oren},
  title     = {Green {AI}},
  journal   = {Communications of the ACM},
  volume    = {63},
  number    = {12},
  pages     = {54--63},
  year      = {2020},
  doi       = {10.1145/3381831}
}

@misc{grattafiori2024llama3,
  author        = {Grattafiori, Aaron and others},
  title         = {The {Llama} 3 Herd of Models},
  year          = {2024},
  eprint        = {2407.21783},
  archiveprefix = {arXiv},
  primaryclass  = {cs.AI},
}

@misc{meta2024llama31card,
  author       = {{Meta}},
  title        = {{Llama} 3.1 Model Card},
  year         = {2024},
  howpublished = {\url{https://github.com/meta-llama/llama-models/blob/main/models/llama3_1/MODELCARD.md}},
  note         = {Accessed 2026-11-18}
}

@misc{mistral2025lca,
  author       = {{Mistral AI}},
  title        = {Our Contribution to a Global Environmental Standard for {AI}},
  year         = {2025},
  howpublished = {\url{https://mistral.ai/news/our-contribution-to-a-global-environmental-standard-for-ai}},
  note         = {Accessed 2026-11-18}
}

@misc{anthony2020carbontracker,
  author    = {Anthony, Lasse F. Wolff and Kanding, Benjamin and Selvan, Raghavendra},
  title     = {Carbontracker: Tracking and Predicting the Carbon Footprint of Training Deep Learning Models},
  note      = {ICML Workshop on Challenges in Deploying and Monitoring Machine Learning Systems},
  year      = {2020},
  eprint        = {2007.03051},
  archiveprefix = {arXiv},}

@inproceedings{you2023zeus,
  author    = {You, Jie and Chung, Jae-Won and Chowdhury, Mosharaf},
  title     = {Zeus: Understanding and Optimizing {GPU} Energy Consumption of {DNN} Training},
  booktitle = {20th USENIX Symposium on Networked Systems Design and Implementation (NSDI '23)},
  pages     = {119--139},
  publisher = {USENIX Association},
  year      = {2023},
  address   = {Boston, MA, USA}
}

@inproceedings{noureddine2022powerjoular,
  author    = {Noureddine, Adel},
  title     = {{PowerJoular} and {JoularJX}: Multi-Platform Software Power Monitoring Tools},
  booktitle = {18th International Conference on Intelligent Environments (IE)},
  pages     = {1--4},
  publisher = {IEEE},
  year      = {2022},
  doi       = {10.1109/IE54923.2022.9826760},
  address   = {Biarritz, France}
}

@misc{sallou2023energibridge,
  author        = {Sallou, June and Cruz, Lu{\'\i}s and Durieux, Thomas},
  title         = {{EnergiBridge}: Empowering Software Sustainability through Cross-Platform Energy Measurement},
  year          = {2023},
  eprint        = {2312.13897},
  archiveprefix = {arXiv},
  primaryclass  = {cs.SE},
}

@software{codecarbon,
  author    = {Courty, Benoit and Schmidt, Victor and others},
  title     = {{CodeCarbon}},
  version   = {3.3.2},
  year      = {2026},
  url       = {https://github.com/mlco2/codecarbon},
  organization = {CodeCarbon contributors}
}

@software{scaphandre,
  author    = {{Hubblo}},
  title     = {Scaphandre},
  version   = {1.0.3},
  year      = {2026},
  url       = {https://github.com/hubblo-org/scaphandre},
  organization = {Hubblo}
}

@software{zeussoftware,
  author    = {{The ML.ENERGY Initiative}},
  title     = {Zeus},
  version   = {0.17.0},
  year      = {2026},
  url       = {https://github.com/ml-energy/zeus},
  organization = {The ML.ENERGY Initiative}
}

@inproceedings{jay2023power,
  author    = {Jay, Mathilde and Ostapenco, Vladimir and Lef{\`e}vre, Laurent and Trystram, Denis and Orgerie, Anne-C{\'e}cile and Fichel, Benjamin},
  title     = {An Experimental Comparison of Software-Based Power Meters: Focus on {CPU} and {GPU}},
  booktitle = {2023 IEEE/ACM 23rd International Symposium on Cluster, Cloud and Internet Computing (CCGrid)},
  pages     = {106--118},
  publisher = {IEEE},
  year      = {2023},
  doi       = {10.1109/CCGrid57682.2023.00020},
  address   = {Bangalore, India}
}

@inproceedings{lipp2021platypus,
  author    = {Lipp, Moritz and Kogler, Andreas and Oswald, David and Schwarz, Michael and Easdon, Catherine and Canella, Claudio and Gruss, Daniel},
  title     = {{PLATYPUS}: Software-based Power Side-Channel Attacks on x86},
  booktitle = {2021 IEEE Symposium on Security and Privacy (SP)},
  pages     = {355--371},
  publisher = {IEEE},
  year      = {2021},
  doi       = {10.1109/SP40001.2021.00063},
  address   = {San Francisco, CA, USA}
}

@inproceedings{patel2024splitwise,
  author    = {Patel, Pratyush and Choukse, Esha and Zhang, Chaojie and Shah, Aashaka and Goiri, {\'I}{\~n}igo and Maleki, Saeed and Bianchini, Ricardo},
  title     = {Splitwise: Efficient Generative {LLM} Inference Using Phase Splitting},
  booktitle = {2024 ACM/IEEE 51st Annual International Symposium on Computer Architecture (ISCA)},
  pages     = {118--132},
  publisher = {IEEE},
  year      = {2024},
  doi       = {10.1109/ISCA59077.2024.00019},
  address   = {Buenos Aires, Argentina}
}

@misc{nvml,
  author       = {{NVIDIA Corporation}},
  title        = {{NVIDIA} Management Library ({NVML}) Reference Manual},
  year      = {2026},
  howpublished = {\url{https://docs.nvidia.com/deploy/nvml-api/}},
  note         = {Accessed 2026-11-18}
}

@techreport{iea2025electricity,
  author      = {{International Energy Agency}},
  title       = {Electricity 2025: Analysis and Forecast to 2027},
  institution = {IEA},
  address     = {Paris},
  year        = {2025},
  url         = {https://www.iea.org/reports/electricity-2025}
}

@misc{ember2026,
  author       = {{Ember}},
  title        = {Yearly Electricity Data},
  year      = {2026},
  howpublished = {\url{https://ember-energy.org/data/yearly-electricity-data/}},
  note         = {CC BY 4.0. Accessed 2026-11-18}
}

\end{document}